\documentclass[aps,prd,reprint,amsmath,amssymb,nofootinbib,floatfix]{revtex4-2}

\usepackage{graphicx}
\usepackage{bm}

\newcommand{\Tp}{T_{\perp}}
\newcommand{\lB}{\ell_B}
\newcommand{\wc}{\omega_c}
\newcommand{\wcz}{\omega_{c0}}

\begin{document}

\title{Squeezing and upconversion with adiabatic guiding-center control}

\author{Wonyong Chung}
\affiliation{Department of Physics, Princeton University, Princeton, New Jersey 08544, USA}

\begin{abstract}
We give the theory of upconversion with no mandated quantum noise for a matter wave's
internal quantum --- the electron's cyclotron quantum, raised at frozen Landau
index --- and demonstrate it in simulated quantum transport through a gate-programmed lattice realization. The mechanism is transport. The magnetic moment is
at once the adiabatic invariant and the quantum number, so a transit to higher field
raises the per-quantum energy $\hbar\wc$ by the traversed field ratio $R$ while the index is conserved. The transit is a symplectic Gaussian channel with unit determinant and therefore a
number-preserving converter, not an amplifier, i.e. the channel has no canonical number gain and the
quantum-mandated added noise is zero in both signal variables. It is the reverse-mode operation of single-electron adiabatic drift spectroscopy, the quantum theory and limits of which are given in a previous work.
Any excess is
environmental via compound-Poisson radiation, which is absent for the cyclotron ground state in cold transits, and the input occupation, which no depth of transit purifies.
The same transit also squeezes.
The position quadrature contracts below the local vacuum as
$s_y=e^{-\Delta x/2\lambda}$, and one decade of field ratio is exactly 10~dB. No
squeezed state of a single electron's motion exists as of yet on any platform; this transit
prepares one, and squeezes a ground-state electron in GaAs at 1~T against a 10~K port ceiling, well above helium-bath temperature.
A chip-scale device runs the transit in exact Lorentz dynamics over one to four decades of field. The
Landau index transits frozen across $R=10^4$, the energy gain equals the traversed ratio, the
ensemble spread demonstrates 10, 20, 30, and 40~dB of absolute
compression, and a cyclotron orbit entering at its zero-point radius follows
$\sqrt{2n{+}1}\,\lB(B)$ from $3.6\,\mu$m to 36~nm. The limit of compression is set at entry by the adiabatic bound
$v_d\le\varepsilon\lambda\wc(B_{\rm entry})$, which is determined by the static potential ramp built into the injection profile of the electrodes.
\end{abstract}

\maketitle

\section{Introduction}\label{sec:intro}

How much quantum noise must a change of carrier frequency add? For amplification the
answer is canon: a linear, phase-preserving amplifier of photon-number gain $G$ must
add at least $(G{-}1)/2$ quanta at its output, half an input quantum at high gain, a
mandate enforced by one commutator to which any hardware is subject
\cite{hausmullen1962,caves1982,clerk2010}. The same calculation states the exemption, which is that the
bound attaches to number gain at fixed mode. A channel that
raises a signal's energy by raising its frequency at fixed quantum number therefore has
no canonical gain for the mandate applies. Such a channel owes nothing, in both quadratures at
once \cite{clerk2010,weedbrook2012}. The exemption is as old as the rule,
since Haus and Mullen's unified amplifier equations covered the parametric
upconverter beside the maser from the start \cite{hausmullen1962}. Number-preserving
upconversion with no added noise remains a standing need wherever quantum signals
must change frequency, namely in the noise budgets of the transduction chains
\cite{lauk2020}, and below the microwave band, where quantum-limited readout does
not exist at the signal frequency and the receiver programs must upconvert first
\cite{kuenstner2025}. For the internal quantum of a matter wave there has been no
channel to classify. In this work we construct one, classify it, and demonstrate its
mechanics with exact Lorentz dynamics and quantum transport simulation in a chip-scale gate-programmed lattice realization.

The channel is transport, and its two conservation laws form one law of squeezed upconversion. The magnetic
moment $\mu=\Tp/B$ of cyclotron motion is the adiabatic invariant of slow field
change, and for a single electron it is also the quantum number,
$\mu=(n{+}\tfrac12)\hbar e/m$ \cite{browngabrielse1986}. Classical $\mu$-conservation
and quantum $n$-conservation are the same statement. In adiabatic transport from a
field $B_{\rm in}$ to $B_{\rm out}=R\,B_{\rm in}$, $n$ is conserved while
$\hbar\wc$ grows by $R$. Every quantum of the transit is raised in place, and the particle
is its own carrier. There is no photonic interface, no pump, and no mode coupling.
The transport is actuated by DC electrode voltages against a static magnetic
gradient in a fixed geometry. Any synchronization in the device is
spatial, set by the particle's motion, and any resonant hardware is in the
readout chain.

The configuration is from Ref.~\cite{chung2026}: a perpendicular exponential
magnetic profile with a matched electrostatic drive is an exactly solvable
single-electron transport problem, and run in its forward direction it is an energy
spectrometer with closed-form quantum limits. This work is the treatment of the reversed mode transport of that work. Here the
reverse transit is treated as what it is, a Gaussian channel, and the preparation
questions are answered as channel statements: what channel the reverse transit is,
what noise it must and does add, what squeezing it delivers, and what a real
geometry constrains.

\section{Upconversion at frozen index}\label{sec:channel}

The configuration is an exponential perpendicular profile $B=B_0e^{-x/\lambda}$
crossed with a static cosine drive whose $E\times B$ drift flow cancels the gradient-$B$ drift
on an energy-matched balanced drift line and carries the particle along the profile at constant velocity
\cite{chung2026}, operated in the adiabatic guiding-center regime, where the potential landscape is gentle
against $\hbar\wc$ and smooth on $\lB$. Reversing the drive voltage reverses the
direction of transit, and run toward increasing field through a transit depth $\Delta x$, the traversed
ratio $R=e^{\Delta x/\lambda}$ multiplies $\hbar\wc$ at fixed $n$, and the delivered
transverse energy is $\Tp^{\rm out}=R\,\Tp^{\rm in}$.

The guiding-center plane is a phase space where both coordinates are laboratory
coordinates, $[\hat X,\hat Y]=i\lB^2$, and $\lB$ itself changes along the transit, so
the channel is stated in locally normalized quadratures $Q=\delta y/\lB$ and
$P_Q=-\delta x/\lB$, each at its own endpoint's magnetic length, with $[Q,P_Q]=i$
and vacuum variance $\tfrac12$. In raw laboratory coordinates the linearized transit
map has determinant $w\equiv B_{\rm in}/B_{\rm out}=e^{-\Delta x/\lambda}$, which is
precisely the rescaling of $\lB^2$ along the transit. Between the normalized quadratures, the balanced
fixed-time transit is the symplectic transfer
\begin{equation}
  T=\begin{pmatrix} s & 0\\ b\,(1{-}w)/s & 1/s\end{pmatrix},\qquad
  s=e^{-\Delta x/2\lambda}=\sqrt{w},
  \label{eq:channel}
\end{equation}
with $\det T=1$ at every depth, field, and temperature. $Q$ contracts by $s$, the
conjugate expands by $1/s$, and the off-diagonal entry is a bulk shear set by the
drive's $y$-curvature on the balanced trajectory, with $b=\cot\theta_0=-1/3.23$ at the reference drive angle $\theta_0$ of Ref.~\cite{chung2026}. The first row is the scalar squeeze factor of
Sec.~\ref{sec:slaw} and the shear completes the two-quadrature accounting and routes
the conjugate and cross components of the radiation noise. Conversion and squeeze
are one operation with one knob, the traversed ratio. No setting converts without
reshaping the guiding-center quadratures, and none squeezes without climbing the
ratio. Depth is the only dial. Because the channel is a
transfer, every property of the delivered state is a re-expressed property of the input state.
The delivered state is the input through $(T,N)$, with input-referred noise
$T^{-1}NT^{-\mathsf T}$, so the input port is part of the noise budget. The channel is per selected input index; superpositions of different $n$ carry
index-dependent transit phases, in this work we treat only the single selected-index
sector.

The energy gain is not amplification. The transit does not amplify a quadrature at fixed
frequency, it raises the frequency at fixed occupation. In receiver language there
is no canonical gain for an added-noise mandate to attach to. The structure that
forces amplifier noise is number gain at fixed mode, and in this channel it is absent by the same adiabatic invariance that freezes the index.

\section{Classification and quantum limits}\label{sec:class}

\begin{figure}[t]
  \centering
  \includegraphics[width=\columnwidth]{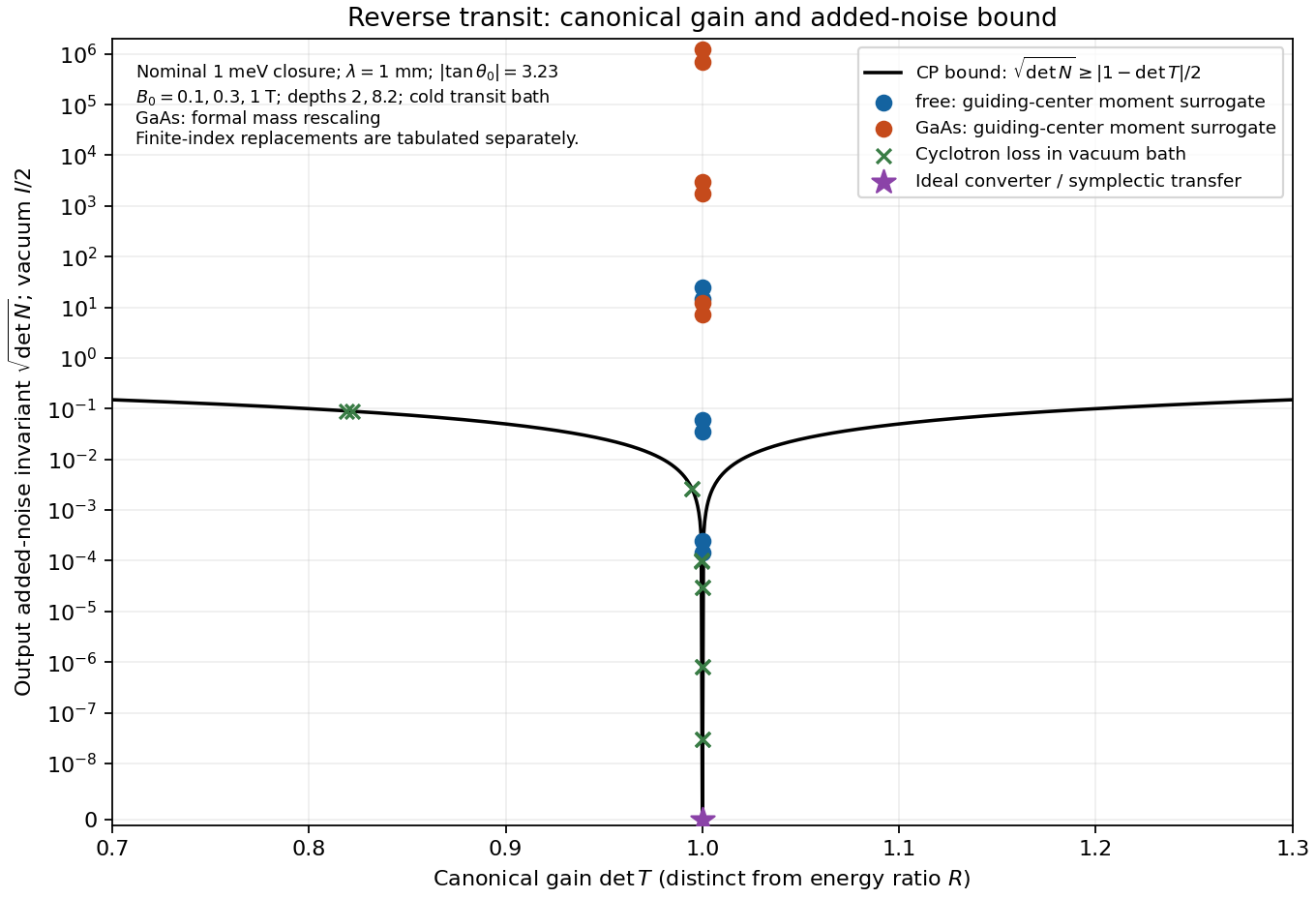}
  \caption{\textbf{The channel against the amplifier mandate.} Output added-noise
  invariant $\sqrt{\det N}$ versus canonical gain $\det T$ for free-electron and GaAs operating
  points at two transit depths. The complete-positivity bound
  $\sqrt{\det N}\ge|1-\det T|/2$ rises on either side of unit determinant and
  vanishes. The transit sits on $\det T=1$ at every depth, field,
  and bath shown, so noise delivered above zero is environmental rather
  than mandated. Any dissipation which overlaps the transit, i.e. cyclotron loss into a
  vacuum bath, moves a point off $\det T=1$ onto the loss branch. Canonical gain is number, not energy gain, so an amplifier sharing this channel's
  energy ratio would sit at $\det T\approx10^4$, far off this axis, and is shown only as a labeled comparison.
  Finite-index replacements for the low-index rows are listed in Table~\ref{tab:atlas}.}
  \label{fig:channel}
\end{figure}

For a single-mode Gaussian channel $(T,N)$, complete positivity requires
$N\succeq0$ together with the inequality
\begin{equation}
  \det N \;\ge\; \frac{(1-\det T)^2}{4}
  \label{eq:cp}
\end{equation}
(vacuum units $V_{\rm vac}=\tfrac12\openone$) \cite{weedbrook2012,clerk2010}, and
the added-noise bounds are the specializations of this inequality: a phase-preserving amplifier of power
gain $G$ must add $(G-1)/2$ quanta at its output, the input-referred half quantum
\cite{caves1982,hausmullen1962,clerk2010}, a loss channel of transmissivity $\eta$
admixes $(1-\eta)/2$, and a channel with $\det T=1$, the present one, is mandated
exactly zero, in both quadratures at once, even with all delivered noise arranged in
one quadrature. 
A contraction in one quadrature mimics loss and energy gain mimics amplification, but loss contracts both quadratures and amplification raises the number. Here the conjugate expands in full and the number is conserved. The device class is determined by $\det T$: a converter, with zero mandated added noise in both quadratures (Fig.~\ref{fig:channel}).
An amplifier with
the energy gain of the four-decade transit of Sec.~\ref{sec:demo} would be mandated
$(G-1)/2\approx5\times10^3$ added quanta at its output, and the converter's actual
delivered excess at the free-electron reference point sits more than six orders of
magnitude below that irrelevant mandate in noise power. Its relevant mandate is
zero. The excess it does carry is environmental.

\emph{Radiation.} Cyclotron emission along the transit dresses the delivered state.
The effect is not recoil, which is Compton-scale and negligible, but dispersive: a
downward jump changes $\mu$ by $\hbar e/m$ and with it the balance of the driven $E \times B$ drift against
the gradient-$B$ drift, so the guiding center is displaced by $-\Delta^*(1-u)$, where
$u=B_{\rm emission}/B_{\rm out}$ and $\Delta^*=\hbar/(m|v_x|)$ is the comb spacing
of the forward spectrometer mode \cite{chung2026}. A late photon emission displaces almost
nothing, but an early one displaces by a full comb tooth. In the cold-bath, high-index,
linear-response treatment the resulting noise is compound-Poisson,
\begin{equation}
  N_{yy}=\tfrac{\Lambda}{6}\,\Delta^{*2}F(w),\qquad F(w)=(1-w)^3(1+3w),
  \label{eq:kernel}
\end{equation}
with $N_{QQ}=N_{yy}/\ell_{B,\rm out}^2$ in delivered-vacuum units and deep-transit
count $\Lambda=[2\alpha/(3|\tan\theta_0|)]\,(eB_{\rm out}\lambda/mc)^2$. At finite
index the count is a downward cascade, binomial at fixed $n$, rather than exactly
Poisson. The statistics matter more than the variance: the dressing is wildly
non-Gaussian, and at the operating points of Sec.~\ref{sec:operating} the typical
delivery is no jump at all. The dressing is also index-dependent in the right
direction. The spontaneous rate at index $n$ is $n\gamma_c$, not
$(n{+}\tfrac12)\gamma_c$ \cite{peilgabrielse1999}. The ground state does not
radiate, so a selected $n=0$ transit through a cold electromagnetic environment has no dressing. But a cold port alone is not sufficient, since absorption
proceeds at $\gamma_c n_b$ even at $n=0$. The condition is cold transit
together with the selected index.
Explicitly, through an electromagnetic environment at temperature $T$, the ground-state
absorption count of the transit is
$\Lambda_{\rm abs}=[4\alpha/(3|\tan\theta_0|)]\,(\lambda k_BT/\hbar c)^2\,
[F(\theta)-F(w\theta)]$, with $F(\theta)=\int_0^\theta y\,dy/(e^y{-}1)$ and
$\theta=\hbar\wcz/k_BT$. Deep transits saturate at a field- and mass-independent
$T^2$ plateau, since the transit always crosses the thermal matching region
$\hbar\wc\approx1.6\,k_BT$. Exponential suppression of the count requires a cold entrance, where
$w\theta\gg1$. The semiclassical $(n{+}\tfrac12)$ rate
is the high-index limit.

\emph{The port.} The channel squeezes and converts whatever enters it. If the
injection is modeled as an oscillator at the entry cyclotron frequency at temperature $T$, in the deep-transit, Rayleigh--Jeans limit of such a model
the delivered thermal variance is $2k_BT/\hbar\wcz$ in delivered-vacuum units,
with $\wcz$ the cyclotron frequency at the delivered field, and it is
depth-independent in this limit. No number of decades purifies the input, because
the occupation that enters is the occupation that is upconverted. Sub-vacuum
delivery under such a port model therefore needs $k_BT\lesssim\hbar\wcz/2$, with
thresholds $66.6$ and $66.9$~mK for $0.1$~T delivery at depths $2\lambda$ and
$8.2\lambda$ (entry fields $13.5$~mT and $27\,\mu$T), or preparation at the entry.
Dissipation overlapping the transit composes with the dissipative element's transfer $T_e$ to $\det(TT_e)=\eta$ and incurs the loss mandate, while dissipation at entry is squeezed forward by the transit.
Cooling therefore belongs at the entry, before the transit.

The distinction between generated and delivered squeezing is standard in
squeezed-light instruments \cite{ligo2013}, where injected squeezing is eaten in
transit by optical loss. Here $\det T=1$ means the channel itself eats nothing, and
unitarity is reserved for the ideal case, since $\det T=1$ with $N>0$ is a noisy
channel, not a unitary. The distinction between ``generated'' and ``delivered'' here is the input occupation and the radiation dressing.

\section{The squeeze factor}\label{sec:slaw}

\begin{figure}[t]
  \centering
  \includegraphics[width=\columnwidth]{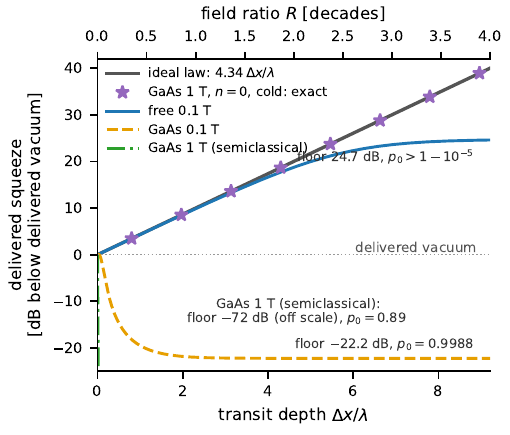}
  \caption{\textbf{The squeeze and its environmental dressing.} Delivered
  position-quadrature squeeze, in dB below the delivered mode's vacuum, versus
  transit depth, for vacuum entry and a cold transit bath in the unconditioned
  Gaussian of Eq.~\eqref{eq:kernel}, at the operating rows of
  Table~\ref{tab:atlas}. The ideal squeeze factor is the transit in decay lengths of
  Eq.~\eqref{eq:slaw}. Each operating point follows it until the radiation dressing takes over
  and sets the delivery at $-10\log_{10}(2N_{QQ}^\infty)$. The floors belong to
  the unconditioned Gaussian surrogate; the zero-emission fractions $p_0$ indicate
  how rarely radiation is emitted at all, and where an index is selected the
  finite-index rate removes it outright, so the GaAs 1~T, $n{=}0$,
  cold-transit-environment row (stars) transits the ideal line.}
  \label{fig:theory}
\end{figure}

Along the balanced transit the position quadrature contracts, relative to
the local vacuum, as
\begin{equation}
  s_y=e^{-\Delta x/2\lambda}=(B_{\rm in}/B_{\rm out})^{1/2},
  \label{eq:slaw}
\end{equation}
which is the first row of Eq.~\eqref{eq:channel} stated as a linear-order scaling factor.
In squeezing currency,
$10\log_{10}(1/s_y^2)=4.34\,(\Delta x/\lambda)$~dB relative to the delivered mode's
vacuum. The transit depth in decay lengths is a decibel ruler, and one decade of
field ratio is exactly 10~dB. Depths add because the ideal transit composes
symplectically, and delivered decibels compose with the port referral of
Sec.~\ref{sec:class} rather than by subtraction of an in-channel loss.
Figure~\ref{fig:theory} shows the transit in decay lengths against the radiation dressing for the
operating rows of Sec.~\ref{sec:operating}. Each row transits the squeeze until its
environmental floor, and the ground-state row never leaves it.

The squeeze relation holds where the drive is locally linear in $y$. A central channel defined by static electrode voltages with a finite road-width
realizes that exactly and confines the residual curvature to the road's margins (i.e. its ``shoulders'') by
design. The vacuum-harmonic cosine term is the origin of the bulk shear of
Eq.~\eqref{eq:channel} and is manifest by the drive's $y$-curvature on the balanced orbit,; however, the shear is realization- and fringe-dependent.
In the drift plane the relative squeeze is $e^{-\Delta x/2\lambda}$ while the
absolute spread contracts as $e^{-\Delta x/\lambda}$. 

\section{Simulated quantum transport and Lorentz dynamics}\label{sec:demo}

\begin{figure}[t]
  \centering
  \includegraphics[width=\columnwidth]{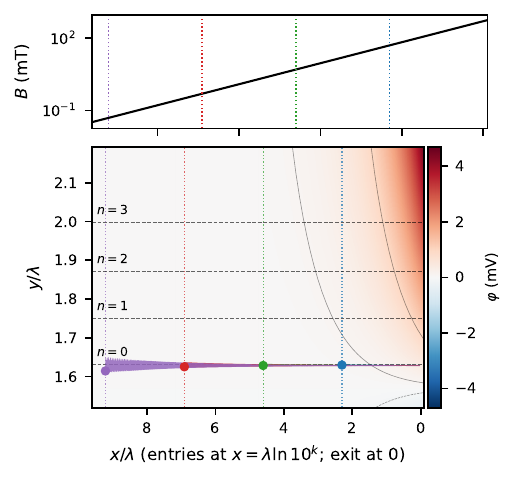}
  \caption{\textbf{The simulated device.} Top: the exponential profile,
  $0.05$~mT at the deepest entry to $0.5$~T at the exit ($\lambda=180\,\mu$m,
  $1.66$~mm end to end); dotted verticals mark the four entries
  $x_k=\lambda\ln10^{k}$. Bottom: the drive potential, with the balance-line
  ladder. One static amplitude carries every index class at its own
  transverse position. The four $n_{\rm eff}=0$ transits are entry-marked and
  merge onto the $n=0$ line. The deepest entry's gyration is visible at its
  release. Contours at $\pm0.1$ and $\pm1$~mV.}
  \label{fig:device}
\end{figure}

The device is simulated at chip-scale with configuration detailed in Fig.~\ref{fig:device}.
The drift plane is set by an exponential perpendicular magnetic gradient with one static drive amplitude, on which trajectories and wavefunction densities of four index classes are simulated, each matched to its own transverse
position, spaced by $\sin(y_n/\lambda)\propto(n{+}\tfrac12)$.
The sign of the drift drive sets the direction of
transit. The transits are exact Lorentz dynamics with no
guiding-center approximation. The conserved invariant, the energy gain, and the
geometric compression of the ensemble spread are taken on the integrated
orbits. Methods of producing the required field configuration and voltage
settings are detailed in Ref.~\cite{apponi2022implementation}, which is written for realizations at classical
scale, but the engineering principles therein apply equally to the mesoscopic.

Adiabaticity is entry-referred, and in the drift plane it is geometric. The
drive sets the transit speed, $v_d=|\cot\theta_0|\,\mu/(e\lambda)$ at the
reference drive angle, so
\begin{equation}
  \varepsilon=\frac{v_d}{\lambda\,\wc(B_{\rm entry})}
  =|\cot\theta_0|\,(n{+}\tfrac12)
  \left[\frac{\lB(B_{\rm entry})}{\lambda}\right]^{2}.
  \label{eq:entrybound}
\end{equation}
The entry bound of a deep compressor is a statement about the smoothness of field change over a single cyclotron orbit ($\lambda$ long against the entry magnetic length), and, for fixed geometry, amounts to a bound on the DC drive dial.
The adiabaticity bound is independent of the injected energy.
A $\lambda=75\,\mu$m realization carries three decades within the bound; a fourth
fourth decade requires $\lambda=180\,\mu$m.

\begin{figure}[t]
  \centering
  \includegraphics[width=\columnwidth]{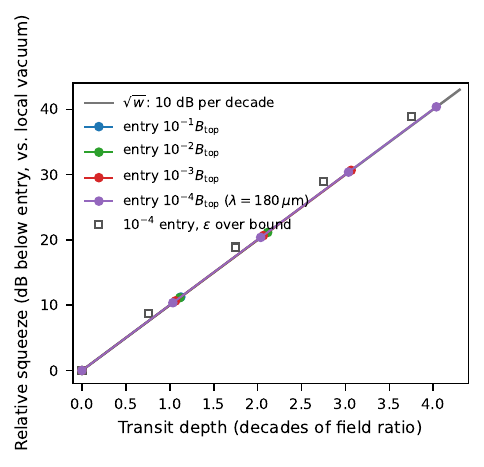}
  \caption{\textbf{The squeeze relation in exact dynamics.} Ensemble
  guiding-center spread, referenced to each index class's balance line and the local
  vacuum (in dB below its entry value) versus transit depth, for the four
  indices. The grey line is the squeeze relation of 10~dB per decade, with no fitted
  parameters. Solid markers: spread above the ensemble floor. Open markers:
  below the floor, where added referencing noise scatters the exits lower.
  Open squares: the deepest entry run over the adiabatic bound
  ($\varepsilon=2.6\times10^{-2}$ at $\lambda=75\,\mu$m). The ensemble
  detaches from the ideal squeeze factor while the invariant wobble grows by $\times13$.}
  \label{fig:slaw}
\end{figure}

Ensembles spanning guiding-center offsets within an envelope $\pm2\lB$ and four initial gyrophases
are launched for each of the four indices. The invariant is conserved to $\le8\times10^{-3}$ at every
transit depth and the transverse-energy gain equals the traversed field ratio.
There are no reflections, and the ensemble spread lands
on the squeeze relation:
10.38, 20.39, 30.39, and 40.39~dB below entry at one through four decades (Fig.~\ref{fig:slaw}).

\begin{figure}[t]
  \centering
  \includegraphics[width=\columnwidth]{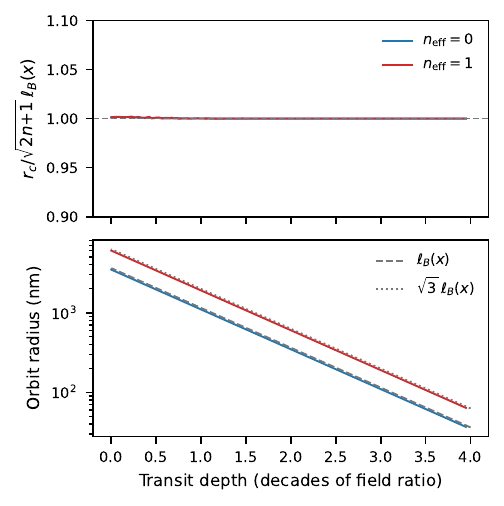}
  \caption{\textbf{The quantum floor.} Top: orbit radius over
  $\sqrt{2n{+}1}\,\lB(B(x))$ for $n_{\rm eff}=0$ and $1$ along the four-decade
  transit. Bottom: the absolute radius
  $3.6\,\mu$m at the deepest entry to 36~nm at the exit ($n_{\rm eff}=0$).
  The first excited rung on $\sqrt3\,\lB$ is shown beside it. All simulations are exact Lorentz dynamics. The quantum floor is carried down with the field.}
  \label{fig:floor}
\end{figure}

How small is the orbit allowed to get? The cyclotron radius at index $n$ is $\sqrt{2n{+}1}\,\lB(B)$
at any field, classically and quantum mechanically alike, so compression
slides the state down its own zero-point scaling: the resized object is the
Planck cell of the guiding-center plane, and the occupation never changes. An
orbit entering at its zero-point radius, $3.6\,\mu$m at the $0.05$~mT entry,
tracks $\lB(B(x))$ across the full device and
lands at 36~nm at $0.5$~T, with the first excited state at $\sqrt3\,\lB$ beside
it (Fig.~\ref{fig:floor}). There is no lower wall at the exit. The quantum
constraints live at the entry, in the adiabatic bound and in the projection
validity, and in the radiation budget.

\begin{figure*}[t]
  \centering
  \includegraphics[width=\textwidth]{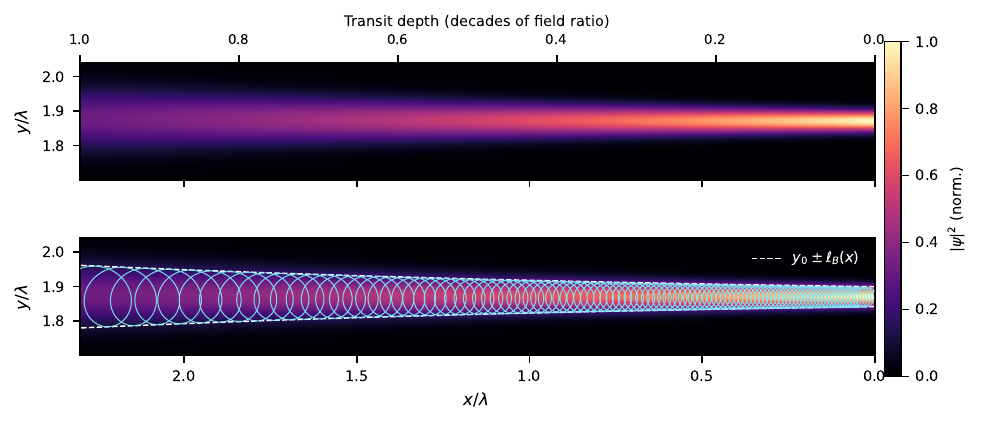}
  \caption{\textbf{The channel as quantum transport.} The
  delivered density $|\psi|^2$ of the $n=0$ channel on a gate-programmed
  lattice at $n=0$, where a single propagating mode enters at
  low-field and transmits at $T=1.00000$. Top: the density alone.
  Bottom: the same data with the exact classical orbit of the same device and
  drive overlaid, and the envelope $y_0\pm\lB(x)$. The state narrows as
  $\lB(x)$, a factor $\sqrt{10}$ across the decade, with the classical twin trajectory
  circling inside. Between teeth the propagating-mode count steps one, two,
  three, with the drift balance setting the rate of admission.}
  \label{fig:kwant}
\end{figure*}

The same configuration runs as quantum transport. On a finite gate-programmed
lattice with leads (effective-mass model), the drift balance
ladder reappears as admission steps. Between levels the propagating-mode
count climbs one, two, three --- and at $n=0$ a single mode enters
at low-field and transmits at $T=1.00000$, with a reflection-free ascent.
Its density narrows as $\lB(x)$ inside the channel, and a classical orbit of the same device and drive is overlaid in (Fig.~\ref{fig:kwant}).
The quantum state transits inside its compressing
zero-point envelope, while its classical trajectory circles within it.

\section{Operating points}\label{sec:operating}

\begin{table*}[t]
\caption{\textbf{Operating points of the squeezed upconverter device.}
Deep transit, at the
two-dimensional reference family: nominal 1~meV delivered transverse energy,
$\lambda=1$~mm, reference drive angle $|\tan\theta_0|=3.23$, cold transit bath.
Per row: the delivery quantum $\hbar\wcz/k_B$; the effective index $n$ at
1~meV delivered transverse energy; the emission count $\Lambda$ per transit; the zero-emission
fraction $p_0=e^{-\Lambda}$ (semiclassical rate); the unconditioned radiation
noise $N_{QQ}$ in delivered-vacuum units (vacuum variance $\tfrac12$); and the
sub-vacuum port threshold under the port model of Sec.~\ref{sec:class}.
Dashes mark rows whose unconditioned surrogate variance alone exceeds the
delivered vacuum, so that no port temperature delivers unconditioned sub-vacuum;
the conditional, no-jump reading (probability $p_0$) retains the ceiling
$\hbar\wcz/2k_B$. The last row is the finite-index replacement where an index is
selected: the ground state does not radiate, and with a cold port and cold transit
environment the GaAs 1~T corner is exact, with $\Lambda=0$, $N=0$, and threshold
$\hbar\wcz/2k_B=10.0$~K.}
\label{tab:atlas}
\begin{ruledtabular}
\begin{tabular}{llcccccc}
Host & $B_0$ (T) & $\hbar\wcz/k_B$ (K) & $n$ & $\Lambda$ & $p_0$ & $N_{QQ}$ & $T^*_{\rm port}$ \\
\hline
free & 0.1 & 0.134 & 85.9 & $5.2\times10^{-6}$ & 0.999995 & $1.7\times10^{-3}$ & 66.9~mK \\
free & 0.3 & 0.403 & 28.3 & $4.7\times10^{-5}$ & 0.999953 & $0.41$ & 36.4~mK \\
free & 1 & 1.34 & 8.1 & $5.2\times10^{-4}$ & 0.99948 & $1.7\times10^{2}$ & --- \\
GaAs & 0.1 & 2.01 & 5.3 & $1.2\times10^{-3}$ & 0.99885 & $84$ & --- \\
GaAs & 0.3 & 6.02 & 1.4 & $1.0\times10^{-2}$ & 0.98966 & $2.0\times10^{4}$ & --- \\
GaAs & 1 & 20.1 & 0.08 & $0.115$ & $0.891$ & $8.4\times10^{6}$ & --- \\
GaAs, $n{=}0$ selected, cold & 1 & 20.1 & 0 & 0 & 1 & 0 & 10.0~K \\
\end{tabular}
\end{ruledtabular}
\end{table*}

Operating numbers are quoted at the two-dimensional reference point of
Ref.~\cite{chung2026} (1~meV, 0.1~T, 1~mm class). Table~\ref{tab:atlas} collects
the family across delivery fields and hosts. At the free-electron reference row the
transit delivers, with near-unit probability, no jump at all.
Rare counts and small variance
are different readings of the same channel, and Eq.~\eqref{eq:kernel} carries the
variance per row. In material the dressing grows as $(B_0\lambda)^2$,
and the semiclassical rows at $0.3$--$1$~T and mm-$\lambda$ carry finite excess.
The excess is mitigated with geometry. At fixed ratio and delivery field the count
falls as $\lambda^2/|\tan\theta_0|$ and the dressing variance as
$\lambda^4/|\tan\theta_0|^3$, so an exfoliated-device $\lambda\sim20\,\mu$m cuts
the per-transit count by a factor of $4\times10^{-4}$ and no-emission delivery
dominates accordingly. Where an index is selected the excess vanishes outright,
because the finite-index rate replaces the semiclassical rate: at GaAs~1~T with
$n=0$, a cold port, and a cold transit environment the dressing is exactly zero,
with the in-material damping modeled as the free-space rate at $m^*$. This is the
quantum-limited corner of the in-material table (Table~\ref{tab:atlas}, last row).

Readout belongs to the forward mode instrument: its transmission comb reads the Landau
index \cite{chung2026}, the index register only, and guiding-center quadrature
readout is a separate chain.

\section{Discussion and comparisons}\label{sec:contrast}

Squeezing of trapped-electron motion has been proposed by trap-parameter control:
an elliptical Penning trap squeezes its radial modes by a time-dependent change of
ellipticity, with magnetron--axial coupling stages at an avoided crossing as the
cooling bus \cite{crimin2021}. That preparation is time-sequenced and
mode-mediated. Geometric squeezing of guiding-center degrees of freedom has been
performed on a rotating atomic gas, through a saddle in the rotating frame,
reaching 7~dB below the standard quantum limit \cite{fletcher2021}. The mechanism
described here differs from both in that the squeezing is a property of the
transport itself. The delivered state is carried by a static landscape with no auxiliary mode, no
resonance, and no rotating frame, and the same transit performs the upconversion. The
device is the spectrometer of Ref.~\cite{chung2026} run backwards
\cite{tully2026patent}. Analysis and preparation are therefore one object with a sign. The
preparation stage costs no new hardware, and its quality is a geometric exponent,
Eq.~\eqref{eq:slaw}.

The preparations above exist as a proposal for the trapped electron and as
a demonstration for neutral atoms; no squeezed state of a single electron's motion
has been prepared on any platform. The electron is the hard case by construction:
it has no internal transition for the laser cooling that serves the atoms and the
ions, and every sub-vacuum resource in its energy range --- microwave-band fields,
circuit-read motion --- lives below a hundred millikelvin. The reverse transit
prepares the state by transport, and the effective mass lifts the delivered quantum to 20~K at
1~T in GaAs, with a sub-vacuum port ceiling of 10.0~K. A helium bath clears it.
The channel offers sub-vacuum physics without the dilution refrigerator and without a pump, and the
cold-transit condition of Sec.~\ref{sec:class} is itself priced: a uniform 4.2~K
environment excites 1.6\% of deep transits, so the delivery is dark with
probability 0.98 at helium temperature, and exactly dark when cold.

Below the microwave band, searches
for wave dark matter are receiver-limited: no photon counter exists at
megahertz-scale $\hbar\omega$, and the upconverter built for that window, a driven
Josephson mixer, reaches below the standard quantum limit only through
back-action-evading protocols whose full realization is still open
\cite{kuenstner2025}. At gigahertz frequencies, counting works --- a superconducting
qubit making quantum non-demolition measurements of cavity photons has bought a
thousandfold search speed-up over the quantum-limited amplifier it replaced
\cite{dixit2021}. The counter proposed for 30--60~GHz is a single trapped
electron's cyclotron state, read through the continuous Stern--Gerlach effect
\cite{devlin2026}, which is precisely the carrier this channel transports.
A quantum absorbed into the cyclotron mode at a
megahertz entry transits at frozen $n$ into the gigahertz decades where counters
exist, with zero mandated noise on the transit, the counter is delivered dark and small --- a
selected $n=0$ state that a cold transit environment leaves unexcited, with the squeezed guiding-center spread sampling less of the field
inhomogeneity that broadens Stern--Gerlach readout. The absorption port at the
entry, signal into electron, is the interface the channel does not contain.

Preparation is the other standing cost. An electron has no internal transition to
laser-cool, so the single-electron platforms all front-end the same way, loading
hot and stochastically and cooling slowly. Trapping and cooling open the list of the trapped-electron processor study \cite{yu2022};
electrons sprayed onto solid neon bind to uncontrolled surface features, and
deterministic trapping is its own design problem \cite{zhou2022,surse2026}.
The
electrons-on-helium blueprint begins with single electrons it must first trap
\cite{kawakami2023}, and the magnetic-moment measurement of record waits out a
cavity-inhibited decay for its cyclotron ground state \cite{fan2023}. The channel presented here is that front end as one static element: a selected $n=0$ electron,
delivered under the port tolerances of Table~\ref{tab:atlas} at an injection energy set by static electrode potentials, into a confinement scale the transit itself converts --- $\lB$
walks from microns to tens of nanometers, so preparation happens where potentials
are gentle and delivery where coupling is strong, i.e. a change of scale that coherent
shuttling and moving of electrons between sites of one pitch does not perform
\cite{takada2019,seidler2022}. The delivery is sequential, one electron per
transit, and mode-matching the exit into a given trap stack is each host's
interface engineering. The forward spectrometer is itself one such host, through
the squeezing lever that its entrance resolution carries \cite{chung2026}.

Ratio and squeeze being one knob is the constraint. An experiment with a pinned
mode frequency (a fixed resonator, an interferometer arm) cannot use this
channel at all, because nothing converts without reshaping the quadratures. Experiments which for which this channel may be used prepare at one field and uses at another. 
For these experiments the combined squeeze and upconversion is the feature: one decade of ratio, ten decibels of squeeze, in the same static element.

\begin{acknowledgments}
The author conceived the study, conducted the derivations and the wrote the physics case. The AI systems Claude Fable~5 and GPT-6 Astra were used to verify the derivations and configure simulations and figures with all settings and configuration of the physical processes directed by the author. The author takes sole responsibility for the scientific content of the paper.
\end{acknowledgments}

\bibliography{refs}

\end{document}